\documentclass[aps,prd,twocolumn,nofootinbib,superscriptaddress,floatfix]{revtex4-2}
\usepackage{amsmath,amssymb,bm,graphicx,booktabs,multirow}
\usepackage{capt-of}
\usepackage{hyperref}

\begin{document}

\title{$\Xi_b^0\to\Xi^0 J/\psi$ and $\Xi_b^0\to\Xi^0\psi(2S)$ decays in the light-front quark model}

\author{Xiao-Nan Li}
\email{lixn@tlu.edu.cn}
\affiliation{School of Electrical and Information Engineering, Tongling University, Tongling 244061, China}

\author{Shuai Xu}
\email{xushuai@zknu.edu.cn(corresponding author)}
\affiliation{School of Physics and Telecommunications Engineering, Zhoukou Normal University, Zhoukou 466001, China}

\date{\today}

\begin{abstract}
Motivated by the recent LHCb observation of $\Xi_b^0\to\Xi^0J/\psi$ and evidence for $\Xi_b^0\to\Xi^0\psi(2S)$, we investigate these color-suppressed decays within the light-front quark model. The $\Xi_b\to\Xi$ transition form factors are evaluated in the spacelike region in the scalar-diquark light-front approach and continued to the timelike region using a three-parameter approximation scheme. We predict branching fractions of $(4.494^{+0.736}_{-0.820})\times10^{-4}$ and $(2.450^{+0.258}_{-0.324})\times10^{-4}$ for the $J/\psi$ and $\psi(2S)$ modes, respectively. Their ratio, $R_{\psi(2S)/J/\psi}=0.545^{+0.033}_{-0.029}$, agrees with the recent LHCb measurement $0.590\pm0.190_{\rm stat}\pm0.040_{\rm syst}$. We also obtain longitudinal polarization fraction 55.7$\%$ of $J/\psi$ mode and predict $\mathcal B(\Xi_b^0\to\Xi^0\eta_c)=(1.955^{+0.385}_{-0.405})\times10^{-4}$, respectively. These predictions can be tested in future measurements of bottom-baryon decays.
\end{abstract}

\maketitle

\section{Introduction}

The LHCb Collaboration has recently reported the first observation of $\Xi_b^0\to\Xi^0J/\psi$ and evidence for $\Xi_b^0\to\Xi^0\psi(2S)$ in proton-proton collision data \cite{LHCb:2026scq}. The measured branching fraction ratio is
\begin{equation}
\begin{aligned}
R_{\psi(2S)/J/\psi}^{\rm exp}
&=\frac{\mathcal B(\Xi_b^0\to\Xi^0\psi(2S))}
        {\mathcal B(\Xi_b^0\to\Xi^0J/\psi)}\\
&=0.590\pm0.190_{\rm stat}\pm0.040_{\rm syst}.
\end{aligned}
\label{eq:Rexp}
\end{equation}
Earlier measurements of related $\Xi_b$ charmonium channels include the LHCb isospin-amplitude analysis \cite{LHCb:2019aci} and the observation of $\Xi_b^-\to\Xi^-\psi(2S)$ by CMS \cite{CMS:2024rbi}.

Both decays proceed through the color-suppressed $b\to s c\bar c$ transition. The same $\Xi_b\to\Xi$ current enters their amplitudes, but is evaluated at $q^2=m_{J/\psi}^2$ and $m_{\psi(2S)}^2$, respectively. Their relative rate therefore probes the momentum dependence of the baryonic transition form factors and the difference between the $J/\psi$ and $\psi(2S)$ decay constants. The common CKM factor, $\Xi_b^0$ lifetime, and effective color coefficient cancel in the branching fraction ratio, reducing its sensitivity to the overall normalization of the factorized amplitude.

The $\Xi_b^0\to\Xi^0J/\psi$ decay has been studied in the covariant confined quark model \cite{Gutsche:2018utw}, generalized factorization \cite{Hsiao:2015cda}, and perturbative QCD (PQCD) \cite{Rui:2023fiz}. The corresponding branching-fraction predictions are $(4.4\pm0.9)\times10^{-4}$, $(4.9\pm3.0)\times10^{-4}$, and approximately $7.5\times10^{-4}$, respectively. These differences reflect the sensitivity of the predicted rates to the baryonic form factors and the color-suppressed amplitudes. Additional constraints on heavy-baryon weak transitions arise from flavor-symmetry studies \cite{Gronau:2013mza,He:2015fwa,Dery:2020lbc}, relativistic quark models \cite{Ebert:2006rp,Faustov:2016pal}, and scalar-diquark analyses \cite{Zhu:2016bra,Guo:2005qa}. Form factors of heavy baryons have also been investigated using light-cone sum rules \cite{Khodjamirian:2011jp,Wang:2015ndk}, lattice QCD \cite{Detmold:2015aaa,Meinel:2016dqj,Meinel:2017ggx}, and helicity-based analyses of related modes \cite{Feldmann:2011xf,Boer:2014kda}. Studies of color-suppressed $\Lambda_b\to\Lambda\psi$ decays in PQCD provide a comparison of the relevant decay mechanism \cite{Rui:2022sdc}. These works concern different transitions or approximations and are not direct measurements of the two channels considered here.

Light-front quark models provide a representation of the hadronic currents in terms of constituent wave functions \cite{Lepage:1980fj,Jaus:1989au,Jaus:1999zv,Jaus:2002sv,Cheng:2003sm}. In this work we calculate the $\Xi_b\to\Xi$ form factors in a scalar-diquark light-front framework~\cite{Zhao:2018zcb}, with the baryon wave-function conventions~\cite{Ke:2007tg,Wang:2017mqp}. The resulting spacelike form factors are fitted with a three-parameter approximation scheme~\cite{Chua:2019yqh} and evaluated at the charmonium mass shells. We also calculate the $J/\psi$, $\psi(2S)$, and $\eta_c$ decay constants using the mixed radial light-front wave functions~\cite{Arifi:2022pal}. We then calculate the branching fractions of the two decay modes, their ratio, and the polarization fractions, as well as the branching fraction of $\Xi_b^0\to\Xi^0\eta_c$. The remainder of this paper is organized as follows. Sec.~\ref{2} presents the nonleptonic decay amplitudes and light-front hadronic quantities. Sec.~\ref{3} presents the numerical results and discussion, and Sec.~\ref{4}summarizes our findings.

\section{Framework}
\label{2}

\subsection{Nonleptonic decay amplitudes}

The effective Hamiltonian for the tree-level $b\to s c\bar c$ transition is
\begin{equation}
\mathcal H_{\rm eff}=\frac{G_F}{\sqrt2}V_{cb}V_{cs}^*
\left[C_1O_1+C_2O_2\right]+{\rm H.c.},
\label{eq:Heff}
\end{equation}
where $O_{1,2}$ are the usual current-current operators. The operator formulation and its heavy-quark setting are discussed in Refs.~\cite{Buchalla:1995vs,Neubert:1993mb}; perturbative and nonfactorizable corrections have been investigated extensively in related nonleptonic channels~\cite{Beneke:1999br,Huber:2016xod}. In generalized factorization \cite{Bauer:1984zv,Bauer:1986bm}, the amplitude for vector charmonium emission, $V=J/\psi$ or $\psi(2S)$, is
\begin{equation}
\mathcal M=\frac{G_F}{\sqrt2}V_{cb}V_{cs}^*a_2
 f_Vm_V\epsilon_\mu^*
\langle\Xi^0|\bar s\gamma^\mu(1-\gamma_5)b|\Xi_b^0\rangle,
\label{eq:MV}
\end{equation}
with
\begin{equation}
\langle V(q,\epsilon)|\bar c\gamma_\mu c|0\rangle
=f_Vm_V\epsilon_\mu^*.
\label{eq:def_fV}
\end{equation}
For later convenience we define
\begin{equation}
C_V=\frac{G_F}{\sqrt2}V_{cb}V_{cs}^*a_2 f_Vm_V.
\label{eq:CV}
\end{equation}
Using the baryonic form factor convention introduced below, the invariant amplitudes can be written as
\begin{align}
A_1&=-C_V\left[g_1+\frac{M_i-M_f}{M_i}g_2\right],&
A_2&=-2C_Vg_2,\label{eq:A12}\\
B_1&= C_V\left[f_1-\frac{M_i+M_f}{M_i}f_2\right],&
B_2&=2C_Vf_2,
\label{eq:B12}
\end{align}
where all form factors are evaluated at $q^2=m_V^2$, $M_i=M_{\Xi_b}$, and $M_f=M_\Xi$.  In the $\Xi_b^0$ rest frame the final-state momentum and energies are
\begin{align}
p_c&=\frac{\lambda^{1/2}(M_i^2,M_f^2,m_V^2)}{2M_i},\label{eq:pc}\\
E_f&=\sqrt{p_c^2+M_f^2},\qquad
E_V=\sqrt{p_c^2+m_V^2},
\end{align}
with $\lambda(x,y,z)=x^2+y^2+z^2-2xy-2xz-2yz$.  The $S$-, $P_1$-, $P_2$-, and $D$-wave amplitudes are \cite{Gutsche:2018utw,Zhao:2018zcb}
\begin{align}
S&=-A_1,\label{eq:S}\\
P_1&=-\frac{p_c}{E_V}
\left[\frac{M_i+M_f}{E_f+M_f}B_1+B_2\right],\label{eq:P1}\\
P_2&=\frac{p_c}{E_f+M_f}B_1,\label{eq:P2}\\
D&=-\frac{p_c^2}{E_V(E_f+M_f)}(A_1-A_2).
\label{eq:D}
\end{align}
The transverse and longitudinal decay widths are then
\begin{align}
\Gamma_T&=\frac{p_c}{4\pi}\frac{E_f+M_f}{M_i}
2\left(|S|^2+|P_2|^2\right),\label{eq:GT}\\
\Gamma_L&=\frac{p_c}{4\pi}\frac{E_f+M_f}{M_i}\frac{E_V^2}{m_V^2}
\left(|S+D|^2+|P_1|^2\right),\label{eq:GL}\\
\Gamma&=\Gamma_L+\Gamma_T,
\label{eq:Gtot}
\end{align}
and the polarization fractions are
\begin{equation}
f_L=\frac{\Gamma_L}{\Gamma},\qquad
f_T=\frac{\Gamma_T}{\Gamma}=1-f_L.
\label{eq:pol}
\end{equation}

For $\Xi_b^0\to\Xi^0\eta_c$, the pseudoscalar decay constant is defined by
\begin{equation}
\langle\eta_c(q)|\bar c\gamma_\mu\gamma_5c|0\rangle
=if_{\eta_c}q_\mu.
\label{eq:feta}
\end{equation}
In the leading form factor approximation (retaining $f_1$ and $g_1$), the factorized amplitude is written as $\mathcal M_P=i\bar u_f(A_P+B_P\gamma_5)u_i$, with
\begin{align}
A_P&=-\lambda_P f_{\eta_c}(M_i-M_f)f_1,\\
B_P&=-\lambda_P f_{\eta_c}(M_i+M_f)g_1,
\label{eq:APBP}
\end{align}
where $\lambda_P=G_FV_{cb}V_{cs}^*a_2/\sqrt2$ and $f_1$, $g_1$ are evaluated at $q^2=m_{\eta_c}^2$. The decay width is
\begin{align}
\Gamma_P=\frac{p_c}{8\pi}\bigg[&
\frac{(M_i+M_f)^2-m_P^2}{M_i^2}|A_P|^2
\nonumber\\
&+\frac{(M_i-M_f)^2-m_P^2}{M_i^2}|B_P|^2\bigg].
\label{eq:GP}
\end{align}

\subsection{Light-front hadronic quantities}

For the $1/2^+\to1/2^+$ baryonic transition, the vector and axial-vector currents are parameterized as \cite{Zhao:2018zcb,Ke:2007tg}
\begin{align}
\langle \Xi(p')|\bar s\gamma^\mu b|\Xi_b(p)\rangle
&=\bar u_f\biggl[f_1\gamma^\mu+
\frac{i f_2}{M_i}\sigma^{\mu\nu}q_\nu \nonumber\\
&\hspace{2em}+\frac{f_3}{M_i}q^\mu\biggr]u_i,
\label{eq:vectorcurrent}\\
\langle \Xi(p')|\bar s\gamma^\mu\gamma_5 b|\Xi_b(p)\rangle
&=\bar u_f\biggl[g_1\gamma^\mu+
\frac{i g_2}{M_i}\sigma^{\mu\nu}q_\nu\nonumber\\
&\hspace{2em}+\frac{g_3}{M_i}q^\mu\biggr]\gamma_5u_i,
\label{eq:axialcurrent}
\end{align}
where $q=p-p'$, $u_{i,f}$ denote the Dirac spinors of the initial and final baryons, respectively.  Since $\epsilon^*\cdot q=0$ for an on-shell vector meson, $f_3$ and $g_3$ do not contribute to the $J/\psi$ and $\psi(2S)$ amplitudes.

The initial $\Xi_b^0$ is represented as an active $b$ quark plus a scalar $[us]$ spectator, while the final $\Xi^0$ is represented as an active $s$ quark with the same spectator.  The Gaussian light-front wave function is \cite{Ke:2007tg}
\begin{equation}
\phi(x,\boldsymbol{k}_\perp)=
4\left(\frac{\pi}{\beta^2}\right)^{3/4}
\sqrt{\frac{\partial k_z}{\partial x}}
\exp\left[-\frac{k_z^2+\boldsymbol{k}_\perp^2}{2\beta^2}\right],
\label{eq:baryonwf}
\end{equation}
where
\begin{align}
M_0^2&=\frac{m_1^2+\boldsymbol{k}_\perp^2}{1-x}
+\frac{m_2^2+\boldsymbol{k}_\perp^2}{x},\label{eq:M0}\\
k_z&=\frac12\left[xM_0-
\frac{m_2^2+\boldsymbol{k}_\perp^2}{xM_0}\right],\label{eq:kz}\\
\frac{\partial k_z}{\partial x}&=
\frac{E_1E_2}{x(1-x)M_0},\label{eq:jac}\\
E_1&=\frac12\left[(1-x)M_0+
\frac{m_1^2+\boldsymbol{k}_\perp^2}{(1-x)M_0}\right],\\
E_2&=\frac12\left[xM_0+
\frac{m_2^2+\boldsymbol{k}_\perp^2}{xM_0}\right].
\end{align}
In the $q^+=0$ frame, $q^2=-\boldsymbol{q}_\perp^2\equiv-Q^2\le0$ and
\begin{equation}
\boldsymbol{k}'_{\perp}=\boldsymbol{k}_\perp+x\boldsymbol{q}_\perp.
\label{eq:kshift}
\end{equation}

The four form factors needed for vector charmonium emission are obtained from \cite{Zhao:2018zcb}
\begin{align}
f_1(-Q^2)&=\int d\mu\,\mathcal I
\left(\boldsymbol{k}_\perp\!\cdot\boldsymbol{k}'_\perp+A_iA_f\right),\label{eq:f1int}\\
g_1(-Q^2)&=\int d\mu\,\mathcal I
\left(-\boldsymbol{k}_\perp\!\cdot\boldsymbol{k}'_\perp+A_iA_f\right),\label{eq:g1int}\\
f_2(-Q^2)&=\frac{M_i}{Q^2}\int d\mu\,\mathcal I
\left[-A_i(\boldsymbol{k}'_\perp\!\cdot\boldsymbol{q}_\perp)
+A_f(\boldsymbol{k}_\perp\!\cdot\boldsymbol{q}_\perp)\right],\label{eq:f2int}\\
g_2(-Q^2)&=\frac{M_i}{Q^2}\int d\mu\,\mathcal I
\left[-A_i(\boldsymbol{k}'_\perp\!\cdot\boldsymbol{q}_\perp)
-A_f(\boldsymbol{k}_\perp\!\cdot\boldsymbol{q}_\perp)\right],
\label{eq:g2int}
\end{align}
where
\begin{align}
A_i&=m_b+(1-x)M_{0i},&
A_f&=m_s+(1-x)M_{0f},
\end{align}
\begin{align}
\mathcal I&=\frac{\phi_f(x,\boldsymbol{k}'_{\perp})\phi_i(x,\boldsymbol{k}_{\perp})}
{\sqrt{(A_i^2+\boldsymbol{k}_\perp^2)(A_f^2+\boldsymbol{k}_\perp'^2)}},
\end{align}
and $d\mu=dx\,d^2\boldsymbol{k}_\perp/[2(2\pi)^3]$.  The $\Xi_b^0\to\Xi^0$ form factors contain the flavor-spin overlap coefficient
\begin{equation}
C_{\Xi_b\Xi}=-\frac{1}{\sqrt2}.
\label{eq:flavor}
\end{equation}

We also calculate the charmonium decay constants within the LFQM. The treatment of the quarkonium radial wave function complements relativized potential-model descriptions and nonrelativistic-QCD analyses of heavy-quarkonium structure~\cite{Godfrey:1985xj,Bodwin:1994jh}.  The $1S$ and $2S$ radial wave functions are mixed according to \cite{Arifi:2022pal}
\begin{align}
\Phi_{1S}&=\cos\theta\,\phi_{1S}+\sin\theta\,\phi_{2S},\\
\Phi_{2S}&=-\sin\theta\,\phi_{1S}+\cos\theta\,\phi_{2S},
\label{eq:mixing}
\end{align}
and
\begin{align}
\phi_{1S}&=\phi(x,\boldsymbol{k}_\perp),\\
\phi_{2S}&=\frac{4\pi^{3/4}}{\sqrt6\,\beta^{7/2}}
(2k^2-3\beta^2)
\sqrt{\frac{\partial k_z}{\partial x}}
\exp\left[-\frac{k^2}{2\beta^2}\right],
\end{align}
where $k^2=k_z^2+\boldsymbol{k}_\perp^2$. The pseudoscalar and vector decay constants are defined by Eqs.~(\ref{eq:feta}) and (\ref{eq:def_fV}).  In the light-front treatment of meson decay constants \cite{Chang:2018zjq}, the expressions for equal constituent masses are
\begin{align}
f_P&=\sqrt6\int\frac{dx\,d^2\boldsymbol{k}_\perp}{(2\pi)^3}
\frac{\Phi(x,\boldsymbol{k}_\perp)}{\sqrt{m_c^2+\boldsymbol{k}_\perp^2}}m_c,
\label{eq:fP_LF}\\
f_V&=\sqrt6\int\frac{dx\,d^2\boldsymbol{k}_\perp}{(2\pi)^3}
\frac{\Phi(x,\boldsymbol{k}_\perp)}{\sqrt{m_c^2+\boldsymbol{k}_\perp^2}}
\left[m_c+\frac{2\boldsymbol{k}_\perp^2}{M_0+2m_c}\right].
\label{eq:fV_LF}
\end{align}

\section{Numerical results and discussion}
\label{3}
Before presenting the numerical results, we summarize the input parameters used in our calculations. Table~\ref{tab:inputs} lists the light-front model parameters, hadronic inputs, and other relevant constants. All masses and Gaussian parameters are given in GeV, while the lifetime is expressed in ps. The light-front parameters marked with an asterisk are varied independently by $\pm10\%$ to estimate the associated uncertainties~\cite{Zhao:2018zcb}.

\begin{table*}[t]
\caption{Light-front, hadronic, and other input parameters.}
\label{tab:inputs}
\begin{ruledtabular}
\begin{tabular}{lclc}
\multicolumn{4}{l}{\textit{Light-front inputs}}\\
\hline
$m_s$ & $0.370$~\cite{Zhao:2018zcb} & $m_c$ & $1.680$~\cite{Arifi:2022pal}\\
$m_b$ & $4.800$~\cite{Zhao:2018zcb} & $m_{[us]}^{*}$ & $0.600$~\cite{Zhao:2018zcb}\\
$\beta_{\Xi_b}^{*}$ & $0.680$~\cite{Zhao:2018zcb} & $\beta_{\Xi}^{*}$ & $0.460$~\cite{Zhao:2018zcb}\\
$\beta_{c\bar c}$ & $0.592$~\cite{Arifi:2022pal} & $\theta$ & $12^\circ$~\cite{Arifi:2022pal}\\
\hline
\multicolumn{4}{l}{\textit{Hadronic inputs}~\cite{ParticleDataGroup:2026mpi}}\\
\hline
$M_{\Xi_b^0}$ & $5.792$ & $M_{\Xi^0}$ & $1.315$\\
$M_{J/\psi}$ & $3.097$ & $M_{\psi(2S)}$ & $3.686$\\
$M_{\eta_c}$ & $2.984$ & $\tau_{\Xi_b^0}$ & $1.472$\\
\hline
\multicolumn{4}{l}{\textit{Other inputs}}\\
\hline
$|V_{cb}|$ & $0.041$~\cite{ParticleDataGroup:2026mpi} & $|V_{cs}|$ & $0.973$~\cite{ParticleDataGroup:2026mpi}\\
$G_F\,(\mathrm{GeV}^{-2})$ & $1.166\times10^{-5}$~\cite{ParticleDataGroup:2026mpi}& $a_2$ & $0.130$~\cite{LHCb:2025jva} \\
\end{tabular}
\end{ruledtabular}
\end{table*}

\subsection{Charmonium decay constants and form factors}

The charmonium decay constants are calculated with the mixed $1S$ and $2S$ wave functions of Ref.~\cite{Arifi:2022pal}. The computed decay constants are summarized in Table~\ref{tab:decayconstants}. For an independent comparison, the vector decay constants can be extracted from measured electronic widths,
\begin{equation}
f_V^{(ee)}=\left[\frac{3m_V\Gamma(V\to e^+e^-)}
{4\pi\alpha^2e_c^2}\right]^{1/2},\qquad e_c=\frac23,
\label{eq:fVee}
\end{equation}
with the widths taken from the Particle Data Group~\cite{ParticleDataGroup:2026mpi}. They give $f_{J/\psi}^{(ee)}=0.416$~GeV and $f_{\psi(2S)}^{(ee)}=0.294$~GeV, while the light-front results are $0.390$ and $0.274$~GeV, respectively, approximately $6\%$--$7\%$ smaller. Table~\ref{tab:decayconstants} shows the experimental $f_{ee}$ uncertainties and the changes in $f_{\rm LFQM}$ under $\theta=12^\circ\pm3^\circ$.

\begin{table}[t]
\caption{Charmonium decay constants in GeV. $f_{\rm LFQM}$ denotes the light-front quark model results; $f_{ee}$ is extracted from measured electronic decay widths.}
\label{tab:decayconstants}
\begin{ruledtabular}
\begin{tabular}{lcc}
State & $f_{\rm LFQM}$ & $f_{ee}$\\
\hline
$\eta_c$ & $0.347^{+0.011}_{-0.012}$ & -- \\
$J/\psi$ & $0.390^{+0.014}_{-0.015}$ & $0.416\pm0.004$ \\
$\psi(2S)$ & $0.274^{+0.020}_{-0.021}$ & $0.294\pm0.006$ \\
\end{tabular}
\end{ruledtabular}
\end{table}

The four baryonic form factors are fitted using ten evenly spaced points in the spacelike region. For each set of baryonic inputs, the ten selected points are fitted by varying $F(0)$, $a_F$, and $b_F$ simultaneously in the three-parameter form~\cite{Chua:2019yqh},
\begin{equation}
F(q^2)=\frac{F(0)}{\left(1-\dfrac{q^2}{M_{\Xi_b}^2}\right)
\left[1-a_F\dfrac{q^2}{M_{\Xi_b}^2}
+b_F\left(\dfrac{q^2}{M_{\Xi_b}^2}\right)^2\right]}.
\label{eq:Chua}
\end{equation}
The central fit parameters, their combined variations, and the fit residuals on the ten fitted spacelike points are displayed in Table~\ref{tab:fit}. The residuals characterize the numerical quality of the continuation ansatz and are distinct from the propagated input variations.

\begin{table*}[t]
\caption{Three-parameter fit coefficients for the $\Xi_b^0\to\Xi^0$ form factors with propagated baryonic input uncertainties. The second column omits and the third includes the flavor-spin overlap $C_{\Xi_b\Xi}=-1/\sqrt{2}$.}
\label{tab:fit}
\begin{ruledtabular}
\begin{tabular}{lcccc}
$F$ & $F(0)$ & $CF(0)$ & $a_F$ & $b_F$ \\
\hline
$f_1$ & $0.328^{+0.047}_{-0.051}$ & $-0.232^{+0.036}_{-0.033}$ & $0.545^{+0.195}_{-0.177}$ & $0.129^{+0.084}_{-0.052}$  \\
$f_2$ & $-0.104^{+0.016}_{-0.015}$ & $0.073^{+0.011}_{-0.011}$ & $1.130^{+0.194}_{-0.178}$ & $0.389^{+0.208}_{-0.158}$  \\
$g_1$ & $0.318^{+0.045}_{-0.048}$ & $-0.225^{+0.034}_{-0.031}$ & $0.454^{+0.197}_{-0.179}$ & $0.169^{+0.070}_{-0.041}$  \\
$g_2$ & $-0.019^{+0.013}_{-0.015}$ & $0.014^{+0.010}_{-0.009}$ & $1.420^{+0.222}_{-0.178}$ & $0.520^{+0.282}_{-0.213}$  \\
\end{tabular}
\end{ruledtabular}
\end{table*}

\begin{figure*}[t]
\centering
\begin{minipage}{0.80\textwidth}
\noindent\includegraphics[width=0.475\linewidth]{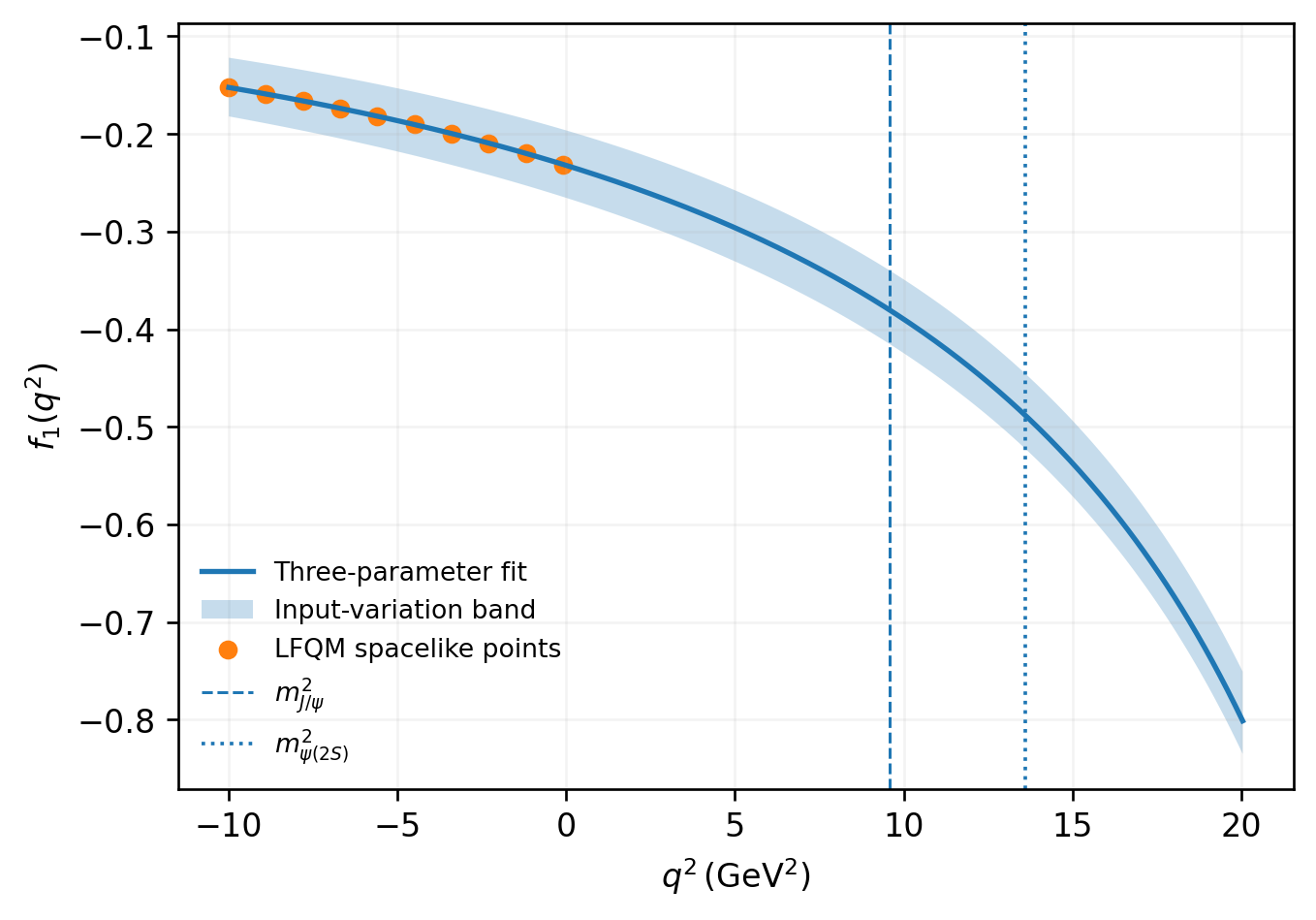}\hfill
\includegraphics[width=0.475\linewidth]{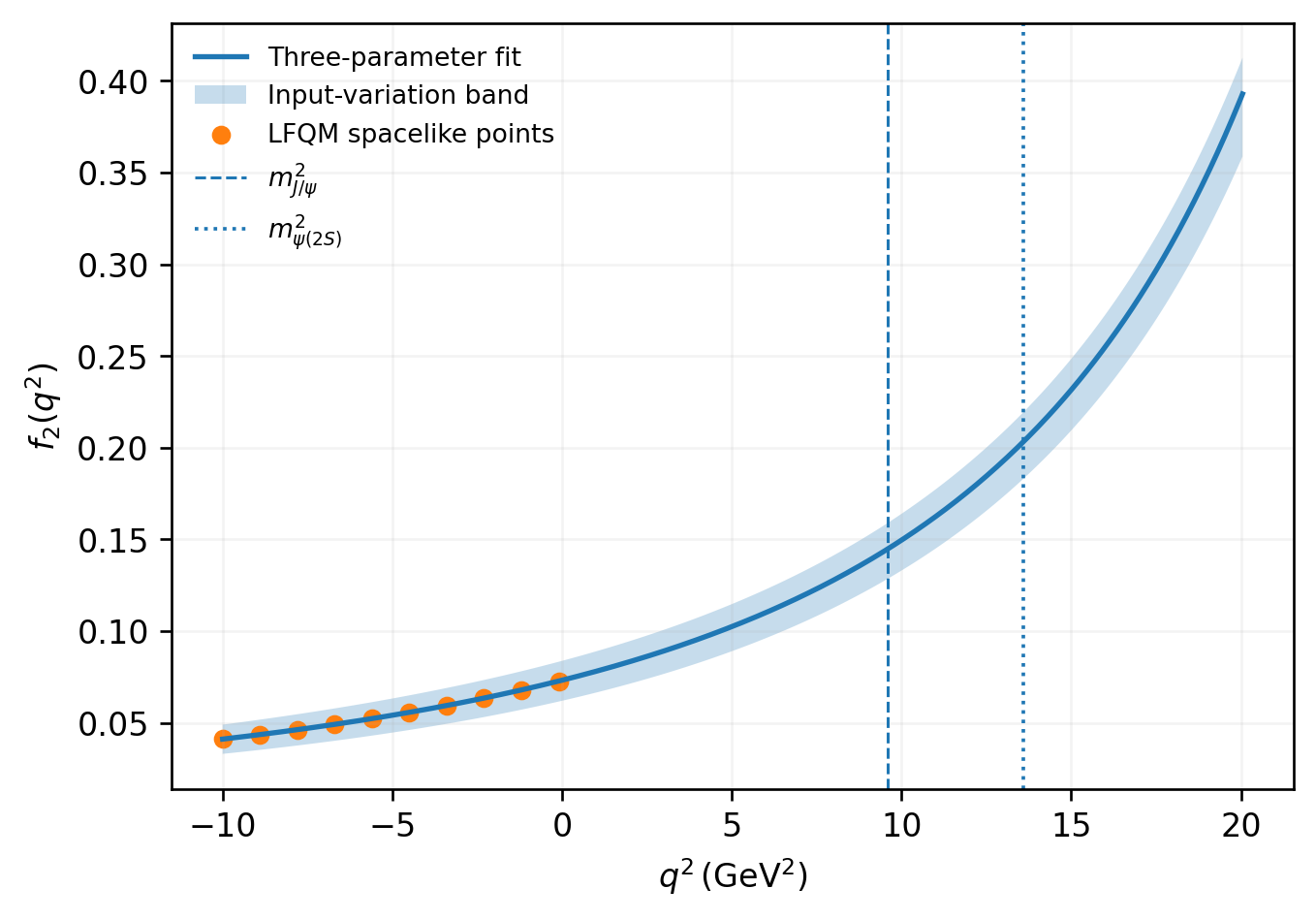}\par\vspace{-0.25em}
\noindent\includegraphics[width=0.475\linewidth]{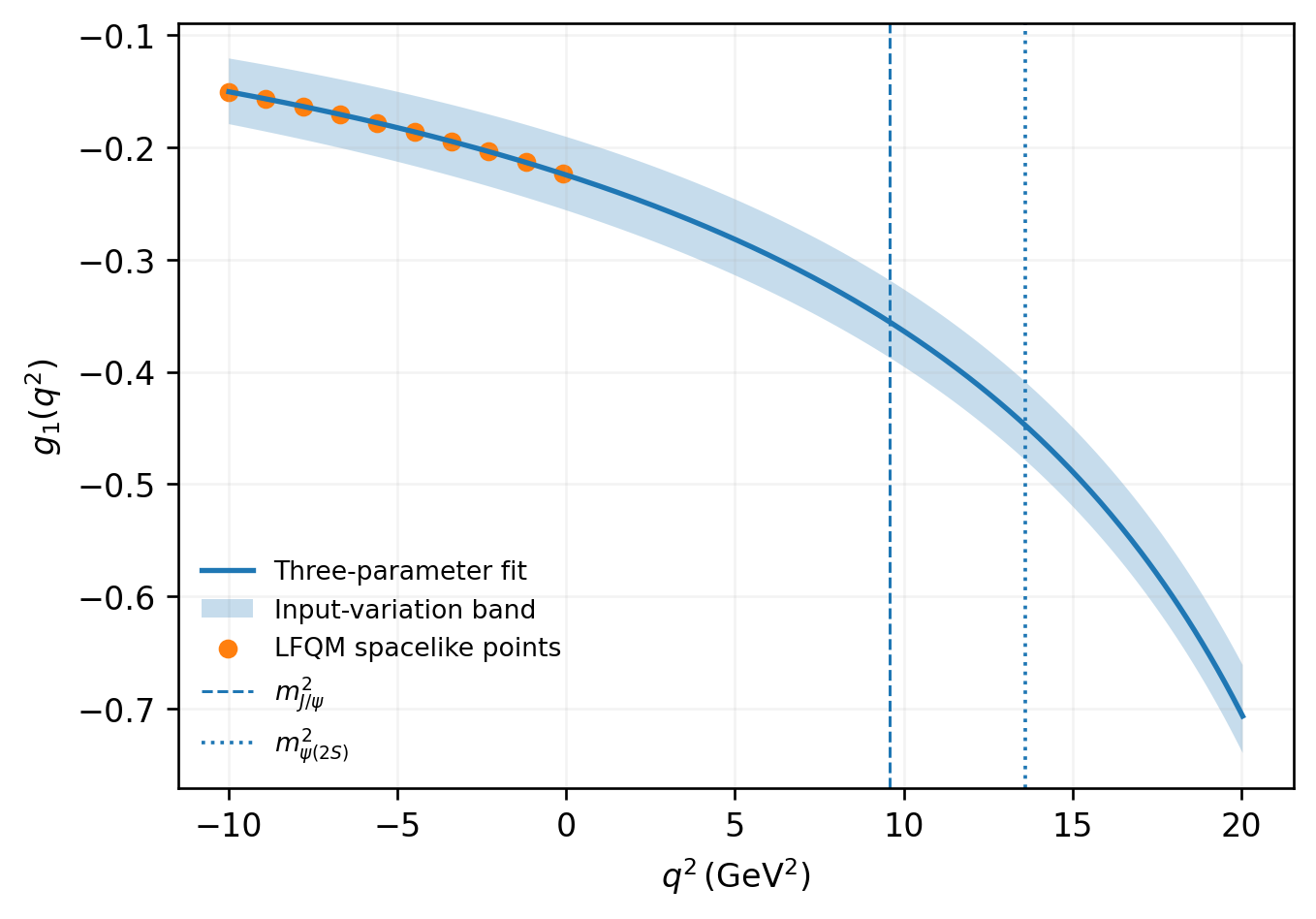}\hfill
\includegraphics[width=0.475\linewidth]{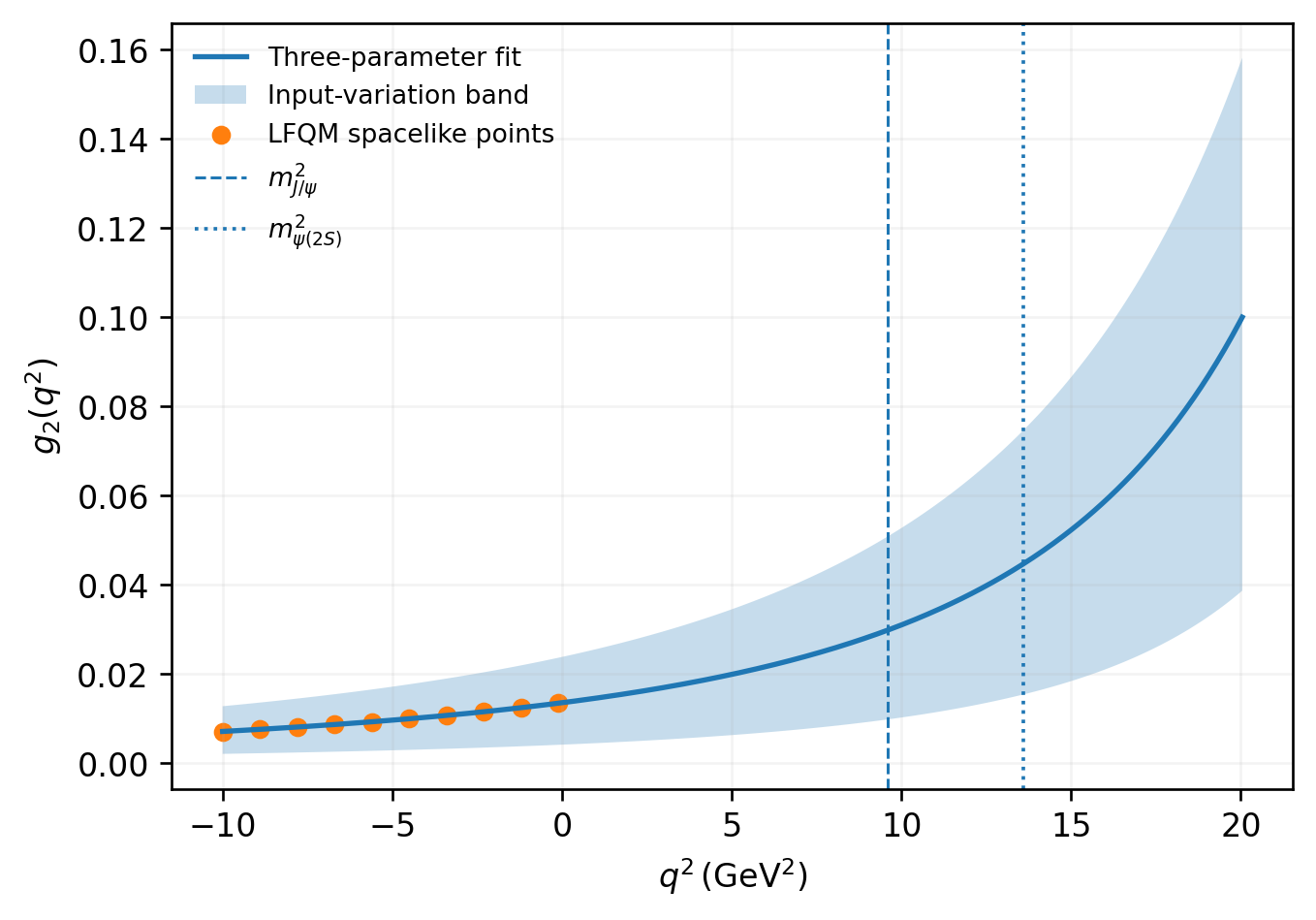}
\end{minipage}
\caption{$\Xi_b^0\to\Xi^0$ transition form factors $f_1(q^2)$ (upper left), $f_2(q^2)$ (upper right), $g_1(q^2)$ (lower left), and $g_2(q^2)$ (lower right).}
\label{fig:ff}
\end{figure*}

Figure~\ref{fig:ff} displays the four form factors obtained from the ten fitted spacelike points. The solid curves represent the three-parameter continuation, while the bands show the propagated baryonic input variations. The two vertical reference lines mark the $J/\psi$ and $\psi(2S)$ mass shells.

The continued form factors at the $\eta_c$, $J/\psi$, and $\psi(2S)$ mass shells are given in Table~\ref{tab:physicalFF}. Their absolute magnitudes increase as the momentum transfer increase. Because the same varied baryonic wave functions generate form factors for all charmonium masses, their uncertainties should be correlated rather than separately sampled in the two vector amplitudes.

\begin{table*}[t]
\caption{$\Xi_b^0\to\Xi^0$ form factors at the charmonium mass. }
\label{tab:physicalFF}
\begin{ruledtabular}
\begin{tabular}{lccccc}
State & $q^2$ (GeV$^2$) & $f_1$ & $f_2$ & $g_1$ & $g_2$\\
\hline
$J/\psi$ & 9.591 & $-0.381^{+0.041}_{-0.035}$ & $0.145^{+0.014}_{-0.016}$ & $-0.356^{+0.037}_{-0.032}$ & $0.030^{+0.021}_{-0.020}$ \\
$\psi(2S)$ & 13.587 & $-0.488^{+0.043}_{-0.034}$ & $0.203^{+0.016}_{-0.020}$ & $-0.447^{+0.039}_{-0.031}$ & $0.045^{+0.030}_{-0.029}$ \\
$\eta_c$ & 8.904 & $-0.366^{+0.040}_{-0.035}$ & $0.137^{+0.014}_{-0.016}$ & $-0.343^{+0.037}_{-0.032}$ & $0.028^{+0.020}_{-0.019}$ \\
\end{tabular}
\end{ruledtabular}
\vspace{0.8em}
\caption{Predicted branching fractions and vector-meson polarization fractions (in units of $10^{-4}$).}
\label{tab:decays}
\begin{ruledtabular}
\begin{tabular}{lccccc}
Mode & $10^4\mathcal B$ & $10^4\mathcal B_L$ & $10^4\mathcal B_T$ & $f_L$ & $f_T$\\
\hline
$\Xi_b^0\to\Xi^0J/\psi$ & $4.494^{+0.736}_{-0.820}$ & $2.505^{+0.434}_{-0.474}$ & $1.989^{+0.304}_{-0.348}$ & $0.557\pm0.007$ & $0.443\pm0.007$ \\
$\Xi_b^0\to\Xi^0\psi(2S)$ & $2.450^{+0.258}_{-0.324}$ & $1.144^{+0.132}_{-0.161}$ & $1.306^{+0.127}_{-0.165}$ & $0.467\pm0.006$ & $0.533\pm0.006$ \\
$\Xi_b^0\to\Xi^0\eta_c$ & $1.955^{+0.385}_{-0.405}$ & -- & -- & -- & -- \\
\end{tabular}
\end{ruledtabular}
\end{table*}

\subsection{Branching fractions}

Using the decay constants in Table~\ref{tab:decayconstants} and the fitted baryonic form factors, we obtain the two vector-mode total, longitudinal and transverse branching fractions shown in Table~\ref{tab:decays}. Our total predictions, with the three baryonic input variations combined as specified above, are
\begin{align}
\mathcal B(\Xi_b^0\to\Xi^0J/\psi)&=(4.494^{+0.736}_{-0.820})\times10^{-4},\label{eq:BRJ}\\
\mathcal B(\Xi_b^0\to\Xi^0\psi(2S))&=(2.450^{+0.258}_{-0.324})\times10^{-4}.\label{eq:BR2S}
\end{align}
The result of the $J/\psi$ mode is close to the CCQM prediction $(4.4\pm0.9)\times10^{-4}$~\cite{Gutsche:2018utw} and compatible with the generalized-factorization estimate $(4.9\pm3.0)\times10^{-4}$~\cite{Hsiao:2015cda}. The polarization-resolved observables and their errors are given in Table~\ref{tab:decays}.

For the branching fraction ratio, we obtain
\begin{equation}
R_{\psi(2S)/J/\psi}=0.545^{+0.033}_{-0.029},
\label{eq:Rth}
\end{equation}
which is consistent with the LHCb measurement in Eq.~(\ref{eq:Rexp}). The common CKM factor, effective color coefficient, and $\Xi_b^0$ lifetime cancel in this ratio within the assumed factorized amplitudes. Its value is then governed by the charmonium decay constants, the $\Xi_b\to\Xi$ form factors, and phase space. The form factors grow in magnitude between the two timelike mass shells, partly compensating the suppression associated with the smaller $\psi(2S)$ decay constant and the reduced phase space.

The longitudinal polarization fractions are predicted to be
\begin{align}
f_L(\Xi_b^0\to\Xi^0J/\psi)&=0.557\pm0.007,\\
f_L(\Xi_b^0\to\Xi^0\psi(2S))&=0.467\pm0.006,
\label{eq:polresults}
\end{align}
with the transverse counterparts given in Table~\ref{tab:decays}. These fractions do not depend on a common $f_V$ or $a_2$, so in the present analysis their quoted uncertainties originate entirely from the propagated baryonic form factors. The $J/\psi$ mode is mildly longitudinally dominated, whereas the $\psi(2S)$ mode is slightly transverse dominated.

For the $\eta_c$ mode, the light-front calculation gives $f_{\eta_c}=0.347$~GeV and predicts
\begin{equation}
\mathcal B(\Xi_b^0\to\Xi^0\eta_c)=(1.955^{+0.385}_{-0.405})\times10^{-4}.
\label{eq:BReta}
\end{equation}
The result is compatible with the earlier estimate $(2.3\pm1.4)\times10^{-4}$~\cite{Hsiao:2015cda}. Its magnitude is comparable to the longitudinal $J/\psi$ branching fraction, $\mathcal B_L(J/\psi)=2.505\times10^{-4}$. After scaling the $\mathcal B_L(J/\psi)$ by $(f_{\eta_c}/f_{J/\psi})^2$, one obtains approximately $1.980\times10^{-4}$.

\section{Summary}
\label{4}
We have studied $\Xi_b^0\to\Xi^0J/\psi$ and $\Xi_b^0\to\Xi^0\psi(2S)$ in the LFQM. The $\Xi_b\to\Xi$ transition form factors were calculated in the scalar-diquark picture and continued to the charmonium mass shells using the three-parameter fit. The charmonium decay constants were obtained from mixed radial light-front wave functions, which is agree with the result from $\Gamma(V\rightarrow e^+ e^-)$. We predict branching fractions of $(4.494^{+0.736}_{-0.820})\times10^{-4}$ and $(2.450^{+0.258}_{-0.324})\times10^{-4}$, respectively. The resulting ratio, $R_{\psi(2S)/J/\psi}=0.545^{+0.033}_{-0.029}$, agrees with the LHCb measurement. Its magnitude reflects the enhancement of the baryonic form factors between the two timelike points, which partially compensates the smaller $\psi(2S)$ decay constant and the reduced phase space.

We further obtain longitudinal polarization fractions $f_L(\Xi_b^0\to\Xi^0J/\psi)=0.557\pm0.007$ and $f_L(\Xi_b^0\to\Xi^0\psi(2S))=0.467\pm0.006$, and the predicted $\Xi_b^0\to\Xi^0\eta_c$ branching fraction is $(1.955^{+0.385}_{-0.405})\times10^{-4}$. These results provide additional observables for future studies of heavy-to-light baryonic transitions.

\section*{Acknowledgements}

We thank Qin Chang, Fu-Sheng Yu, and Yu-Kuo Hsiao for their valuable discussions and encouragement. This work is supported by the Anhui Provincial Department of Education Scientific Research Project (Grant No.2025AHGXZK40010).

\end{document}